\documentclass[
reprint,
superscriptaddress,
preprintnumbers,
nofootinbib,
 amsmath,amssymb,
 aps, physrev,
]{revtex4-2}

\usepackage{graphicx}
\usepackage{dcolumn}
\usepackage{bm}
\usepackage{hyperref}
\usepackage{mathrsfs} 
\usepackage{physics}
\usepackage{comment}
\usepackage{url}
\usepackage{xcolor}

\newcommand{\Fe}{\mathcal{F}_\mathrm{e}}
\newcommand{\Fp}{\mathcal{F}_\mathrm{p}}

\begin{document}

\preprint{IFT-UAM/CSIC-26-180}

\title{\textbf{Toward an Efficient Separation of Individual Signals and Stochastic Backgrounds\\in Future Pulsar Timing Arrays} 
}%

\author{Kazuya Furusawa}
\email{E-mail: furusawa.kazuya.m8@s.mail.nagoya-u.ac.jp}
\affiliation{%
Graduate School of Science, Nagoya University, Furo-cho, Chikusa-ku, Nagoya, Aichi, 464-8602, Japan
}%
\author{Sachiko Kuroyanagi}%
\email{E-mail: sachiko.kuroyanagi@csic.es}
\affiliation{%
Instituto de F\'{i}sica Te\'{o}rica UAM-CSIC, Universidad Aut\'{o}noma de Madrid, 28049 Madrid, Spain
}%
\affiliation{%
Graduate School of Science, Nagoya University, Furo-cho, Chikusa-ku, Nagoya, Aichi, 464-8602, Japan
}%
\author{Kiyotomo Ichiki}
\email{E-mail: ichiki.kiyotomo.a9@f.mail.nagoya-u.ac.jp}
\affiliation{%
Graduate School of Science, Nagoya University, Furo-cho, Chikusa-ku, Nagoya, Aichi, 464-8602, Japan
}%
\affiliation{
Kobayashi-Maskawa Institute for the Origin of Particles and the Universe, Nagoya University, Chikusa-ku, Nagoya, Aichi, 464-8602, Japan
}%
\affiliation{
Institute for Advanced Research, Nagoya University, Furocho, Chikusa-ku, Nagoya, Aichi 464-8602, Japan
}%
\affiliation{
National Astronomical Observatory of Japan, 2-21-1 Mitaka, Tokyo 181-8588, Japan
}%

\date{\today}

\begin{abstract}
Gravitational wave background (GWB) from supermassive black hole binaries (SMBHBs) is one of the most promising signals for detection with
upcoming pulsar timing array (PTA) observations.
In future PTA datasets from the Square Kilometre Array (SKA), multiple continuous gravitational waves (CGWs) from individually loud SMBHBs may coexist with the stochastic GWB.
Since the presence of CGWs can bias parameter estimation of the stochastic GWB, the joint characterization of CGWs and the stochastic GWB is a key challenge for future PTA observations.
However, this requires high-dimensional parameter estimation due to the large number of parameters in CGWs.
In this paper, we propose a reduced-likelihood formulation for the simultaneous search based on the $\Fe$-statistic, which models CGWs with only Earth term and the GWB, and enables efficient Bayesian inference.
As a proof of concept, we first apply our method to simple mock datasets in which the CGW contains only the Earth term, and demonstrate that the likelihood can successfully distinguish a CGW from the GWB. We then analyze simulated datasets that include the pulsar term of the CGW and find that its contribution is largely absorbed into the noise component, resulting in a persistent parameter bias, particularly in the estimation of the GWB, even when a large number of pulsars are included. As a possible remedy, we propose adding a common uncorrelated red-noise component and find that doing so can mitigate the bias. Our results highlight that, although pulsar terms must be treated carefully in the simultaneous search, the $\mathcal{F}_e$-statistic remains a computationally efficient and effective tool for future PTA analyses.
\end{abstract}
\maketitle

\section{Introduction}
Pulsar timing arrays (PTAs) provide a powerful way to probe gravitational waves (GWs) by monitoring multiple millisecond pulsars (MSPs) over several decades. 
MSPs emit radio pulses with extremely stable periods, and GWs induce tiny deviations in the pulse arrival times. In particular, GWs imprint common signals with characteristic spatial patterns across all MSPs in the array. Therefore, by jointly analyzing the pulse arrival times of all MSPs, 
we can detect low-frequency GWs in the range of
$10^{-9}~\mathrm{Hz}$ to $10^{-7}~\mathrm{Hz}$. 
Several PTA collaborations are currently operating worldwide, such as NANOGrav \citep{McLaughlin:2013ira}, EPTA \citep{Kramer:2013kea}, PPTA \citep{Manchester:2012za}, IPTA \citep{Hobbs:2009yy}, InPTA \citep{Joshi:2018ogr}, CPTA \citep{Lee:2016zpc}, and MPTA \citep{Miles:2022lkg}, and these collaborations have independently reported evidence of a stochastic gravitational wave background (GWB), a superposition of unresolved GWs \citep{NANOGrav:2023gor, EPTA:2023fyk, Reardon:2023gzh, Xu:2023wog, Miles:2024seg}. 
The leading candidate for the origin of this signal is an assembly of GWs from supermassive black hole binaries (SMBHBs), whose masses are typically in the range of $10^{6}M_\odot$–$10^{10}M_\odot$. However, cosmological GW sources may also contribute to the same frequency band, including inflationary GWs and cosmic strings (see, e.g., \cite{NANOGrav:2023hvm, EPTA:2023xxk}). 
Therefore, the origin of the observed GWB has not yet been conclusively established.
Future observations are expected to provide further insight into the nature of the signal, particularly through upcoming data releases from the IPTA and next-generation PTA experiments with the Square Kilometre Array (SKA) project \cite{Janssen:2014dka}.

If SMBHBs are indeed the dominant source of the signal, an important distinguishing signature in upcoming observations is the emergence of individual continuous gravitational waves (CGWs) from nearby SMBHBs in addition to the unresolved stochastic GWB.
The next-generation PTA in the SKA era can detect multiple MSPs with high timing precision and can achieve much higher sensitivity than current observations: 1000 MSPs with noise levels below 100~ns and 100-200 MSPs with noise levels below 50 ns \citep{Weltman:2018zrl}.
According to the recent prediction of the SKAO PTA team \citep{Shannon:2025ska}, the SKA-PTA can utilize 174 MSPs in the AA4 phase and can resolve up to 30-40 CGWs in 20 years. 
Therefore, it is highly likely that a stochastic GWB and multiple CGWs will be simultaneously observed in future PTAs.

Several studies have already addressed this situation \citep{Becsy:2019dim,Valtolina:2023tes,Ferranti:2024jsh}.
They performed Bayesian parameter estimation for the injected GWB in the mock data analysis, considering specific SMBHB population scenarios. 
Their results clearly indicate that, if we analyze the data assuming only the existence of GWB, the presence of CGW biases the predictions of the GWB spectrum\footnote[1]{More recently, \citet{Witt:2026nvk} systematically investigated this tendency across a wide range of CGW parameters, such as sky location, chirp mass, and CGW frequency.}.
Therefore, as we look toward the future of PTAs in the SKA era, the presence of CGWs is becoming increasingly significant, and it is essential to develop a detection method that can simultaneously identify multiple CGWs and GWB.
However, if we form a PTA with $N_\mathrm{p}$ pulsars and identify $N_\mathrm{GW}$ CGWs and a GWB with a simple power-law spectrum, we generally need to estimate $8N_\mathrm{GW}+N_\mathrm{p}(1+N_\mathrm{GW})+2$~parameters in total. Since the numbers of available pulsars and target CGWs in the SKA-PTA are approximately $N_\mathrm{p}\sim \mathcal{O}(10^2)$ and $N_\mathrm{GW}\sim \mathcal{O}(10)$, respectively, straightforward parameter estimation of these signals requires high computational cost and must handle multimodal parameter estimation.

The $\mathcal{F}$-statistic is a promising approach to deal with this anticipated scenario. 
It is a widely used detection statistic for CGWs and was first developed for ground-based GW detectors \citep{Jaranowski:1998qm}.
Compared with a full likelihood search over all signal parameters, the $\mathcal{F}$-statistic enables searches in a reduced parameter space by analytically maximizing the likelihood over the extrinsic parameters.
Previous work has developed a detection pipeline for CGW search based on the $\Fe$- and $\Fp$-statistics \citep{Ellis:2012zv}.
The same work demonstrated that, even if pulsar terms are neglected, the $\Fe$-statistic can resolve the Earth term of a CGW using more than 50 pulsars. 
\citet{Babak:2011mr} and \citet{Petiteau:2012ib} have shown that the $\Fe$-statistic can resolve multiple CGWs when combined with an optimization algorithm (e.g., a genetic algorithm).
Furthermore, the $\Fe$-statistic serves as a computationally efficient pre-search for CGW signals, providing efficient proposal distributions and reducing the computational cost of subsequent Bayesian analyses such as \texttt{BayesHopper} \citep{Becsy:2019dim}, with similar benefits potentially available for \texttt{QuickCW} \citep{Becsy:2022pnr}.
Recent PTA analyses have applied the $\mathcal{F}$-statistic in a frequentist approach and placed upper limits on the CGW amplitude \citep{Babak:2015lua, EPTA:2023gyr, Zhao:2025sea}.

Recently, \citet{EPTA:2023gyr} and \citet{Sardesai:2025opt} have confirmed that incorporating or marginalizing the common uncorrelated red noise (CURN) can mitigate bias from the GWB in the $\Fe$- and $\mathcal{F}_\mathrm{p}$-statistics in a frequentist approach. 
CURN is a red-noise process with a common spectrum across all pulsars but no spatial correlations between them; it therefore shares some features with a GWB, while lacking the spatial correlations described by the Hellings--Downs curve.
These works demonstrate that the $\mathcal{F}$-statistic can possibly handle CGW searches in the presence of a GWB.
In our previous work \cite{Furusawa:2025res}, we showed that the $\Fe$-statistic can separate a CGW from a GWB if the GWB is included as a noise component, and that such noise modeling becomes crucial in the SKA era.
However, in that study, the GWB parameters were fixed for simplicity when searching for CGWs, whereas in practice the GWB and CGW parameters must be inferred simultaneously.

In this work, we propose a reduced likelihood that incorporates the $\Fe$-statistic and jointly fits CGWs and the GWB within a Bayesian framework, rather than a frequentist one.
Notably, since we adopt the $\Fe$-statistic, the number of parameters is only $3N_\mathrm{GW}+2$, thereby enabling an efficient separation of multiple CGWs from the GWB compared with directly sampling the full parameter space.
As a proof of concept, we conduct a simple mock data simulation using a minimal set of components, as in \citet{Furusawa:2025res}, and evaluate whether this approach is valid for future PTA analyses.
Since our signal model neglects the pulsar terms, we also discuss how this treatment affects the simultaneous search and propose a possible prescription.

This paper is organized as follows. 
In Sec.~\ref{sec:our modeling}, we review our mock data simulation and the methodology of the $\mathcal{F}$-statistic based on \cite{Furusawa:2025res}.
In Sec.~\ref{sec:results}, we present the results of our mock data simulation and evaluate the performance of the simultaneous search using the $\Fe$-statistic.
In Sec.~\ref{sec:summary&discussion}, we summarize our study and propose incorporating the $\Fe$-statistic into the realistic pipeline. 

\section{simulation and methodology}\label{sec:our modeling}
In this section, we summarize our mock data simulations and the methodology of the $\mathcal{F}$-statistic.
Since our goal is a proof of concept, we construct simple mock datasets with minimal components, consisting of a CGW, a GWB, and white noise.

\subsection{Timing model}\label{subsec:timing model}
In our simulation, we assume an array of $N_\mathrm{p}$ MSPs and observe deviations in the time of arrival (TOA) of their pulses over the total observation period $T_\mathrm{obs}$.
Timing residuals are constructed from deterministic signals $s_\alpha$ and stochastic noise components $n_\alpha$, given as 
\begin{equation}
\label{our dataset}
    x_\alpha = s_\alpha + n_\alpha~,
\end{equation}
where $\alpha = 1,2,\cdots, N_\mathrm{p}$ is the index of pulsars. 

The signal component is induced by GWs from individual sources, which can generally be written as
\begin{equation}
    h_{\mu\nu}(t,\hat{\Omega}) = \sum_{A=+, \times} h_{A}(t,\hat{\Omega})e_{\mu\nu}^A(\hat{\Omega})~,
\end{equation}
where $\mu, \nu = 0, 1, 2, 3$ are the indices of the coordinates, $\hat{\Omega}$ is the unit vector representing the direction of GW propagation, and $e_{\mu\nu}^A(\hat{\Omega})$ are the basis tensors for each polarization state $A=+,\times$. 

We now derive the general form of the signal component in the timing residuals.
We denote by $t$ the observer's time at the Earth, and by $t_{\mathrm{p},\alpha} = t - (1+\hat{\Omega}\cdot\hat{p}_\alpha)L_{\mathrm{p},\alpha}/c$ the time at which the GW passes pulsar-$\alpha$, located at a distance $L_{\mathrm{p},\alpha}$ from the Earth. Here, $\hat{p}_\alpha$ is the unit vector pointing toward the sky position of pulsar-$\alpha$.
Then the timing residual induced by GWs consists of two contributions, the Earth term $s_\alpha^\mathrm{E}$ and the pulsar term $s_\alpha^\mathrm{P}$:
\begin{equation}
\label{timing_residual_GW}
\begin{split}
    s_\alpha(t) = &\sum_{A=+,\times}F_\alpha^{A}(\hat{\Omega})\int_{0}^{t}\dd t^\prime \Delta h_{A,\alpha}(t^\prime,\hat{\Omega})\\
    &= s^\mathrm{P}_\alpha(t_{\mathrm{p},\alpha}) - s^\mathrm{E}_\alpha(t) \,.
\end{split}
\end{equation}
Here, we define the difference in $h_A$ between the Earth and pulsar-$\alpha$ as $\Delta h_{A,\alpha}(t, \hat{\Omega}) = h_A(t_{\mathrm{p},\alpha},\hat{\Omega})- h_A(t, \hat{\Omega})$. 
The antenna pattern function of pulsar-$\alpha$ for polarization $A$ is
\begin{equation}
    F^A_\alpha(\hat{\Omega}) = \frac{1}{2}\frac{\hat{p}_\alpha^\mu\hat{p}_\alpha^\nu}{1+\hat{\Omega}\cdot\hat{p}_\alpha}e^A_{\mu\nu}(\hat{\Omega})~.
\end{equation}
Both the Earth term and the pulsar term can be expressed as a linear combination of the two GW polarizations weighted by the antenna pattern functions.
For example, the Earth term has the form 
\begin{equation}
    s^\mathrm{E}_\alpha(t) = F^+_\alpha(\hat{\Omega}) s_+(t) + F^\times_\alpha(\hat{\Omega}) s_\times(t).
\end{equation}
In particular, for a CGW generated by a single SMBHB in a circular orbit, the explicit waveforms are given by
\begin{equation}
\label{eq:<2.1> CGW_explicit}
\begin{split}
    s_+(t) = 2\frac{(G\mathcal{M}_c)^{5/3}}{c^4d_L}&(\pi f)^{-1/3}\Big[\sin2\Phi(t)\frac{1+\cos^2\iota}{2}\cos2\psi\\
    &+ \cos2\Phi(t)\cos\iota\sin2\psi\Big],\\
    s_\times(t) = 2\frac{(G\mathcal{M}_c)^{5/3}}{c^4d_L}&(\pi f)^{-1/3}\Big[\sin2\Phi(t)\frac{1+\cos^2\iota}{2}\sin2\psi \\
    &- \cos2\Phi(t)\cos\iota\cos2\psi\Big],
\end{split}
\end{equation}
where $\iota$ and $\psi$ are the binary inclination angle and the polarization angle, respectively. The quantity $\mathcal{M}_c$ denotes the redshifted chirp mass of the SMBHB, and $d_{\mathrm{L}}$ is the luminosity distance to the source. The GW frequency observed at Earth is denoted by $f$. Since the frequency evolution is negligible over the observational period considered here, we treat $f$ as constant. The orbital phase can therefore be approximated as $\Phi(t)=\pi f t+ \Phi_0$, where $\Phi_0$ is the initial phase of the binary.

The rms strain amplitude of the GW produced by an SMBHB, averaged over the inclination and polarization angles, is given as
\begin{equation}
\label{single GW strain}
h_{s}(f) = \frac{8}{10^{1/2}}\frac{(G\mathcal{M}_c)^{5/3}}{c^4d_L}(\pi f)^{2/3},
\end{equation}
and its characteristic strain amplitude can be obtained by taking into account the number of cycles in one frequency bin $\Delta f = 1/T_\mathrm{obs}$ during the observational period $T_\mathrm{obs}$ as, 
\begin{equation}
h_{c, \mathrm{CGW}}(f) = h_s(f)\sqrt{f/\Delta f} \,.
\end{equation}
Since the luminosity distance and chirp mass enter the Earth term only through the combination $h_s \propto \mathcal{M}_c^{5/3}/d_L$, the Earth term induced by a single SMBHB is characterized by 7 parameters ($\phi$, $\theta$, $f$, $h_s$, $\iota$, $\psi$, $\Phi_0$), where $\phi$ and $\theta$ are the azimuthal and polar angles of the source’s sky location.

For the pulsar term, the source's contribution has the same form as the Earth term.
However, the GW frequency and the phase are replaced by
\begin{equation}
f_{\mathrm{p},\alpha} = f - \frac{\dd f}{\dd t}\cdot\Delta t_{\mathrm{p},\alpha},
\end{equation}
and
\begin{equation}
\label{phase of PT}
\begin{split}
    \Phi_{\mathrm{p},\alpha} &= \Phi_0 + \pi f t_{\mathrm{p},\alpha} - \pi (\frac{\dd f}{\dd t}\Delta t_{\mathrm{p},\alpha})\cdot t\\
    &= \Phi_0 + \pi f t - \Phi_{\alpha,0} - \pi (\frac{\dd f}{\dd t}\Delta t_{\mathrm{p},\alpha})\cdot t,\\
\end{split}
\end{equation}
where $\Delta t_{\mathrm{p},\alpha} = t - t_{\mathrm{p},\alpha}$ and $\Phi_{\alpha,0} = \pi f L_{\mathrm{p},\alpha}(1+\hat{\Omega}\cdot\hat{p}_\alpha)/c$~\citep{Ellis:2013nrb}. 
For a circular SMBHB, the time evolution of the GW frequency is given by
\begin{equation}
    \frac{\dd \ln f}{\dd t} = \frac{96}{5}\Big(\frac{G\mathcal{M}_c}{c^3}\Big)^{5/3}(\pi f)^{8/3}.
\end{equation}
Therefore, the pulsar term has $N_\mathrm{p}$ additional parameters, namely 
the pulsar distances, $L_{\mathrm{p},\alpha}$, which are typically unknown.
By incorporating pulsar terms in the signal modeling, we can capture the frequency evolution of a target binary and can therefore identify its chirp mass and luminosity distance independently. Furthermore, although the number of unknown parameters is theoretically $8+N_\mathrm{p}$ for a single CGW source, the pulsar phases $\Phi_{\alpha,0}$ are also treated as free parameters to absorb the large uncertainty in the pulsar distance and deviations in binary evolution~\citep{NANOGrav:2014ijq,Babak:2015lua,Zhu:2016det}. Accordingly, the timing residual induced by a single SMBHB has $8+2N_\mathrm{p}$ parameters, in total.

The noise component is constructed as a combination of two contributions: white noise $n_{\mathrm{WN}, \alpha}$ and a GWB $n_{\mathrm{GWB}, \alpha}$,
\begin{equation}
    n_\alpha = n_{\mathrm{WN}, \alpha}+ n_{\mathrm{GWB}, \alpha} \,.
\end{equation}
The white noise is stationary and Gaussian, with a mean of zero and a root mean square of $\sigma_{{\rm n},\alpha}$. 
The GWB is an ensemble of unresolved GWs arriving from all directions in the sky. It is expressed by the sum of the discrete Fourier modes
\begin{equation}
    n_{\mathrm{GWB},\alpha} = \sum_{k=1}^{N_\mathrm{mode}}\tilde{a}_{k,\alpha}\sin \Big(\frac{2\pi k}{T_\mathrm{obs}}t\Big) + \tilde{b}_{k,\alpha}\cos \Big(\frac{2\pi k}{T_\mathrm{obs}}t\Big) 
\end{equation}
where $N_\mathrm{mode}$ is the number of Fourier modes we treat in our simulation, and $\tilde{a}_{k, \alpha}$ and $\tilde{b}_{k,\alpha}$ are the stochastic Fourier coefficients. Assuming that different frequency modes are independent, the Fourier coefficients follow a multivariate Gaussian distribution with zero mean and covariance $\langle \tilde{a}_{k,\alpha}\tilde{a}_{l,\beta}\rangle = \langle \tilde{b}_{k,\alpha}\tilde{b}_{l,\beta}\rangle =  \Gamma^\mathrm{HD}_{\alpha\beta}\delta_{kl}\varphi(f_k)\Delta f$, 
where $\varphi(f) \equiv h_{c, \mathrm{GWB}}^2(f)/(12\pi^2 f^3)$ denotes the power spectral density of the GWB and $\Gamma^\mathrm{HD}_{\alpha\beta}$ encodes the spatial correlations between pulsars. Conventionally, the characteristic strain spectrum of the GWB is modeled as a power law,
\begin{equation}
    h_{c, \mathrm{GWB}}(f) =  A_g\Big(\frac{f}{1~\mathrm{yr}^{-1}}\Big)^{\alpha_g} \,.
    \label{eq:power_law}
\end{equation}
For a GWB generated by a population of SMBHBs in circular orbits, the spectral index is expected to be $\alpha_g=-2/3$.
In this case, the current estimate of the amplitude is $A_g=2.4_{-0.6}^{+0.7}\times 10^{-15}$, as reported by the NANOGrav 15-year dataset \citep{NANOGrav:2023gor}. 
Assuming an isotropic GWB, the spatial correlation is described by the Hellings--Downs curve~\cite{Hellings:1983fr},
\begin{equation}
    \Gamma^\mathrm{HD}_{\alpha\beta} = \frac{3}{2}\chi_{\alpha\beta}\ln{\chi_{\alpha\beta}}-\frac{1}{4}\chi_{\alpha\beta}+\frac{1}{2}(1+\delta_{\alpha\beta}),
\end{equation}
where we define $\chi_{\alpha\beta} = (1 - \cos\theta_{\alpha\beta})/2$ with $\theta_{\alpha\beta}$ denoting the angular separation between pulsars $\alpha$ and $\beta$.

\subsection{Likelihood estimation and the $\Fe$-statistic}
We now introduce the likelihood function and describe its modification based on the $\Fe$-statistic.
Hereafter, the timing residuals of an individual pulsar are represented as a vector with $N_\mathrm{TOA}$ components.
When written in boldface, the timing residual represents an $N_\mathrm{TOA}N_\mathrm{p}$-dimensional vector, where the residuals of all pulsars are stacked vertically as follows:
\begin{equation}
\label{bold notation}
\vb{x}=\mqty(
\vec{x}_1\\
\vec{x}_2\\
\vdots\\
\vec{x}_{N_\mathrm{p}}
), 
\vb{s}=\mqty(
\vec{s}_1\\
\vec{s}_2\\
\vdots\\
\vec{s}_{N_\mathrm{p}}
), 
\vb{n}=\mqty(
\vec{n}_1\\
\vec{n}_2\\
\vdots\\
\vec{n}_{N_\mathrm{p}}
)~,
\end{equation}
where $\vec{x}_\alpha$, $\vec{s}_\alpha$ and $\vec{n}_\alpha$ are the data vectors of pulsar-$\alpha$ with $N_{\rm TOA}$ dimensions whose components are computed by the formulation in Sec.~\ref{subsec:timing model}.

Assuming that the noise is stationary and Gaussian, its likelihood $\mathcal{L}$ can be expressed as
\begin{equation}
\label{eq:likelihood}
    \mathcal{L}(\vb{n}) = \frac{1}{\sqrt{\det2\pi\Sigma_\mathrm{n}}}\exp\Big(-\frac{1}{2}\vb{n}^T\Sigma_\mathrm{n}^{-1}\vb{n}\Big) \,.
\end{equation}
Here, $\Sigma_\mathrm{n} \equiv \langle \vb{n}\vb{n}^T \rangle$ is the noise covariance matrix, which is determined by the modeling of the noise component (i.e. $\Sigma_\mathrm{n}=\Sigma_\mathrm{WN}+\Sigma_\mathrm{GWB}$). 
The covariance matrix of white noise is expressed as
\begin{equation}
    \Sigma_\mathrm{WN,\alpha\beta} = \langle\vb{n}_{\mathrm{WN},\alpha}\vb{n}_{\mathrm{WN},\beta}^T\rangle = \sigma^2_{\mathrm{n},\alpha} \delta_{\alpha\beta}I_{N_\mathrm{TOA}}, 
\end{equation}
where $I_{N_\mathrm{TOA}}$ is an $N_\mathrm{TOA} \times N_\mathrm{TOA}$ identity matrix.
In the likelihood, a GWB is also incorporated into the noise matrix, which is described as
\begin{equation}
\Sigma_{\mathrm{GWB},\alpha\beta} = \langle \vb{n}_{\mathrm{GWB},\alpha} \vb{n}_{\mathrm{GWB}, \beta}^{T} \rangle= \Gamma^\mathrm{HD}_{\alpha\beta}F\varphi_{\mathrm{GWB}} F^{T}.
\label{noise matrix of GWB}
\end{equation}
Here, $F$ is the Fourier design matrix with dimension $N_\mathrm{TOA} \times 2N_\mathrm{mode}$ (see e.g.~\cite{Taylor:2021yjx} for details), and $\varphi_\mathrm{GWB}$ is the covariance matrix between the Fourier amplitudes of a GWB with $2N_\mathrm{mode}\times2N_\mathrm{mode}$ dimension, given by
\begin{equation}
\varphi_{\mathrm{GWB}} = \frac{1}{T_\mathrm{obs}}\mqty(\frac{h_c^2(f_1)}{12\pi^2f_1^3} & 0 & \cdots & 0\\
0 & \frac{h_c^2(f_1)}{12\pi^2f_1^3} & \cdots & 0\\
\vdots & \vdots & \ddots & \vdots\\
0 & 0 & \cdots & \frac{h_c^2(f_{N_\mathrm{mode}})}{12\pi^2f_{N_\mathrm{mode}}^3}
) \,.
\end{equation}
The covariance matrix of the CURN model $\Sigma_{\mathrm{CURN},\alpha\beta}$ has the same form as Eq.~\eqref{noise matrix of GWB}, except that it replaces the spatial pattern $\Gamma^\mathrm{HD}$ with $\Gamma_{\alpha\beta}^\mathrm{CURN} = \delta_{\alpha\beta}$.

For convenience, hereafter we define 
the noise-weighted inner product of two vectors $\mathbf{x}$ and $\mathbf{y}$ as
\begin{equation}
    \langle\vb{x}|\vb{y}\rangle \equiv \vb{x}^{T}\Sigma_\mathrm{n}^{-1}\vb{y} \,.
    \label{eq:innerproduct}
\end{equation}
Then, we can rewrite the log-likelihood as 
\begin{equation}
\begin{split}
    \ln\mathcal{L} &= -\frac{1}{2}\ln\mathrm{det}(2\pi\Sigma_\mathrm{n}) - \frac{1}{2}\langle\vb{x}|\vb{x}\rangle + \langle\vb{x}|\vb{s}\rangle-\frac{1}{2}\langle\vb{s}|\vb{s}\rangle\\
    &= -\frac{1}{2}\ln\mathrm{det}(2\pi\Sigma_\mathrm{n}) - \frac{1}{2}\langle\vb{x}|\vb{x}\rangle + \ln\Lambda
\end{split}
\end{equation}
where $\ln\Lambda \equiv \ln[\mathcal{L}(\vb{x}|\mathcal{H}_1)/ \mathcal{L}(\vb{x}|\mathcal{H}_0)]$ denotes the likelihood ratio between the null hypothesis $\mathcal{H}_0$ and the alternative hypothesis $\mathcal{H}_1$. Here, the null hypothesis assumes $\vb{x} = \vb{n}$, while the alternative hypothesis assumes $\vb{x} = \vb{s} + \vb{n}$. Note that $\ln\Lambda$ includes all CGW parameters; accordingly, maximizing $\ln\Lambda$ 
with respect to these parameters yields the maximum-likelihood estimates of the injected CGW signal.

Indeed, the formalism of the $\Fe$-statistic enables us to reduce the number of CGW parameters that must be optimized in the likelihood.
In the following, we consider the $\Fe$-statistic for a single CGW source ($N_\mathrm{GW}=1$).
In this formulation, only the Earth term is included in the signal model. Accordingly, the single-source signal is characterized by 7 parameters: the source position and the observed frequency ($\phi$, $\theta$, $f$) are treated as intrinsic parameters, while ($h_s$, $\iota$, $\psi$, $\Phi_0$), which reflect the source properties, are treated as extrinsic parameters. By explicitly separating the extrinsic and intrinsic parameters, the CGW signal can be expressed as~\citep{Babak:2011mr,Ellis:2012zv}:
\begin{equation}
\label{CGW_temp}
    s_\alpha = \sum_{i=1}^{4}a_i(h_s,\iota,\psi,\Phi_0)A^{i}_{\alpha}(\phi,\theta, f, t)~,
\end{equation}
where $a_i(h_s,\iota, \psi, \Phi_0)$ and $A_\alpha^i(\phi, \theta, f,  t)$ 
depend only on the extrinsic and intrinsic parameters,
respectively~\footnote[2]{Even if $N_\mathrm{GW}$ CGWs exist, we can extend the $\Fe$-statistic simply by extending the index $i$ to run from $1$ to $4N_\mathrm{GW}$.}. Using this expression, we can rewrite the log-likelihood ratio as
\begin{equation}
\begin{split}
\label{log-likelihood}
    \ln\Lambda = a_iX^i-\frac{1}{2}a_iM^{ij}a_j~,\\
\end{split}
\end{equation}
where $X^i\equiv \langle \vb{x}|\vb{A}^i \rangle$ and $M^{ij}\equiv\langle \vb{A}^i|\vb{A}^j\rangle$.
Since $\ln\Lambda$ is expressed in a quadratic form with respect to the extrinsic factors $a_i$, it can be analytically maximized over $a_i$ using the following procedure:
\begin{equation}
\begin{split}
    0 = &\pdv{\ln\Lambda}{a_k}\Big|_{a=\hat{a}} = X^k - M^{ik}\hat{a}_i\\
    &\therefore \hat{a}_i = M_{ij}X^j~,
\end{split}
\end{equation}
where $M_{ij} = (M^{ij})^{-1}$ and the hat denotes the value at the maximum. These four conditions eliminate four degrees of freedom from the log-likelihood ratio.
Using the optimized extrinsic parameters $\hat{a}_i$, the statistical quantity $\Fe$, the $\Fe$-statistic, is defined as the reduced log-likelihood ratio:
\begin{equation}
\label{reduced likelihood}
\Fe\equiv\ln\Lambda(a=\hat{a},\phi,\theta,f) = \frac{1}{2}X^iM_{ij}X^j \,.
\end{equation}
Therefore, we finally obtain the reduced log-likelihood given as 
\begin{equation}
    \ln\mathcal{L}_{\Fe} = -\frac{1}{2}\ln\mathrm{det}(2\pi\Sigma_\mathrm{n}) - \frac{1}{2}\langle\vb{x}|\vb{x}\rangle + \Fe.
\end{equation}
Thanks to the $\Fe$-statistic, the 7 CGW parameters are reduced to 3 intrinsic parameters. Consequently, the reduced likelihood for the joint inference of the CGW and GWB depends on only 5 parameters: the 3 CGW parameters $(\phi,\theta,f)$ and the 2 GWB parameters $(A_\mathrm{g},\alpha_g)$.

Note that $\Fe$ also depends on the GWB parameters through the noise covariance matrix appearing in the inner product defined in Eq.~\eqref{eq:innerproduct}
and, accordingly, the CGW search is influenced by the presence of a GWB~\cite{Furusawa:2025res}. 
Thus, it is necessary to maximize the full likelihood, rather than $\Fe$ alone, in order to correctly infer the CGW parameters.
Conversely, it has been shown that neglecting the CGW contribution when maximizing the likelihood biases the estimation of the GWB parameters \citep{Becsy:2023qul, Ferranti:2024jsh}. This further motivates a simultaneous search for CGWs and a GWB, requiring the maximization of $\ln\mathcal{L}_{\Fe}$ in order to accurately infer both sets of parameters.
For this reason, we adopt a Bayesian approach for the simultaneous search, rather than the frequentist framework employed in \cite{Babak:2015lua,EPTA:2023gyr, Sardesai:2025opt}.\footnote[3]{Recently, \citet{Tao:2026red} also proposed the same strategy in the context of a different approach, the $\mathcal{T}$-statistic. However, they have not yet considered CGW searches in the presence of a GWB.} 
This approach naturally extends the $\Fe$-statistic to future PTA observations in which both CGWs and the GWB are expected to be detected.

Once the best-fit parameters $(\hat{\phi}, \hat{\theta}, \hat{f}, \hat{A}_\mathrm{g}, \hat{\alpha}_\mathrm{g})$ are obtained, we can determine $\vb{A}^i$, $X^i$, and $M_{ij}$, and consequently compute the optimal extrinsic parameters $\hat{a}_i$. Combining the resulting $\hat{a}_i$ with $\hat{A}^i$, we can then reconstruct the CGW signal in the dataset.

Note that, when we formulate the reduced likelihood, the pulsar terms are omitted from the signal model, thereby reducing the number of CGW parameters from $8+2N_\mathrm{p}$ to $3$.
\citet{Ellis:2012zv} suggested that the contribution from the pulsar term becomes negligible when the number of pulsars exceeds 50. PTAs in the SKA era can achieve this setup.
However, a recent study \citep{Ferranti:2024jsh} suggests that this approximation may induce biases into the joint analysis of CGWs and a GWB.
In Sec.~\ref{sec:results}, we assess whether neglecting the pulsar terms is justified within a Bayesian framework.

\section{Results}
\label{sec:results}
In this section, we validate our approach using a simple mock dataset. To focus on the separation of CGWs from the GWB, we consider only the minimal components in the simulated data: white noise, a GWB, and a single CGW.
First, we demonstrate that the $\Fe$-statistic can effectively disentangle a CGW from the GWB and mitigate biases in the estimation of GWB parameters. 
For simplicity, we begin with the idealized case in which only the Earth term of the CGW is included in the dataset.
Second, we consider a more realistic scenario in which the pulsar term is also present and investigate its impact on the simultaneous search.
Finally, we propose a possible prescription for mitigating the bias induced by the pulsar term.

\begin{figure}
\centering
\includegraphics[width=0.99\columnwidth]{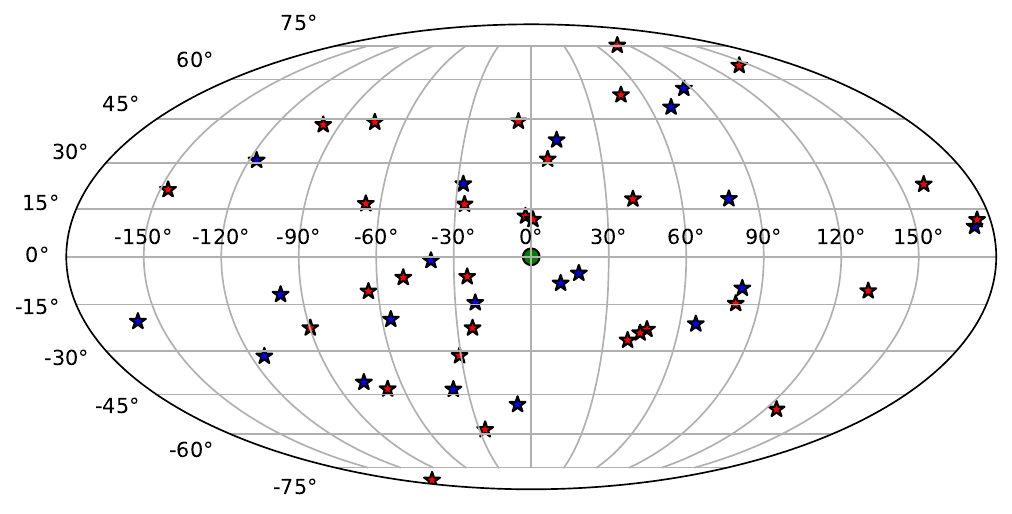}
\caption{Illustration of the pulsar distribution used in our PTA simulations, shown in a sky map. The 20 blue stars represent the pulsars included in the simulations with $N_\mathrm{p}=20$, while the red stars indicate the additional 30 pulsars included in the simulations with $N_\mathrm{p}=50$. The green circle indicates the sky position of the injected CGW source, whose parameters are listed in Table~\ref{tab:inj_params}.
}
\label{fig:skymap}
\end{figure}

In the following simulations, the observation time is set to $T_\mathrm{obs} = 10$ $\mathrm{yr}$, and the cadence $\Delta t$ is set to $\Delta t = 2$ $\mathrm{weeks}$ for all pulsars.
We take $N_\mathrm{mode}=30$ in our simulation.
For simplicity, the mock dataset contains a single CGW ($N_\mathrm{GW}=1$) with a fixed frequency $f_\mathrm{obs} = 5/T_\mathrm{obs} = 16~\mathrm{nHz}$ and a fixed sky location $(\phi,\theta)=(\pi,\pi/2)$. We choose the GWB amplitude such that the GWB dominates over the white-noise contribution at $f=f_\mathrm{obs}$, while the CGW amplitude is chosen to satisfy $\lambda_\mathrm{fore} = h_{c,\mathrm{CGW}}^2/(h_{c,\mathrm{CGW}}^2+h_{c,\mathrm{GWB}}^2)=0.8$.
We randomly sample pulsar sky locations from an isotropic distribution, as shown in Fig.~\ref{fig:skymap}. All noise levels are assumed to be $\sigma_{{\rm n},\alpha} = \sigma_\mathrm{n}=10~\mathrm{ns}$, and all pulsars are assumed to have a distance of $L_\mathrm{p}=1~\mathrm{kpc}$.

To perform Bayesian inference, we use \texttt{MultiNest}, a nested-sampling algorithm particularly efficient for exploring multimodal parameter spaces \citep{Feroz:2008xx,Feroz:2009de}, implemented through the Python package \texttt{pyMultiNest} \citep{Buchner:2014nha}.
In Table~\ref{tab:inj_params}, we summarize the injected values of the CGW and GWB parameters, together with their prior distributions and ranges adopted in the Bayesian analysis.

\begin{table}
\centering
\begin{tabular}{cccc}
\hline
\text{Parameter} & \text{Prior} & \text{Range} & \text{Injected}\\
\hline
\hline
$\phi$ & \text{Uniform} & [$0, 2\pi$] & $\pi$\\
\hline
$\cos\theta$ & \text{Uniform} & [$-1, 1$] & $\cos{\pi/2}=0$\\
\hline
$\log_{10} f$ & \text{Uniform} & [$-9, -7$] & $-7.80$\\
\hline
$\log_{10} A_g$ & \text{Uniform} & [$-18, -11$] & $-15.0$\\
\hline
$\alpha_g$ & \text{Uniform} & [$-2.5, 1.0$] & $-2/3$\\
\hline
$\log_{10} h_s$ & - & - & $-14.8$\\
\hline
$\cos\iota$ & - & - & $\cos{1}$\\
\hline
$\psi$ & - & - & $1.0$~[rad]\\
\hline
$\Phi_0$ & - & - & $1.0$ ~[rad]\\
\hline
$\log_{10} \mathcal{M}_c/M_\odot$ & - & - & $9.0$\\
\hline
\end{tabular}
\caption{
Prior distributions, ranges, and injected values of the parameters in our mock data simulations.
}
\label{tab:inj_params}
\end{table}

\subsection{Case 1: $\Fe$-statistic without pulsar term}
First, we evaluate the performance of our reduced likelihood based on the $\Fe$-statistic in a simultaneous search.
In this case, for simplicity, we consider only the Earth term of the CGW signal. 
This setup is identical to that adopted in our previous work \citep{Furusawa:2025res}; however, in that study the GWB parameters were fixed during the CGW search. Here, the GWB parameters are simultaneously inferred together with the CGW parameters, providing a more self-consistent treatment.

\begin{figure}
\centering
\includegraphics[width=0.99\columnwidth]{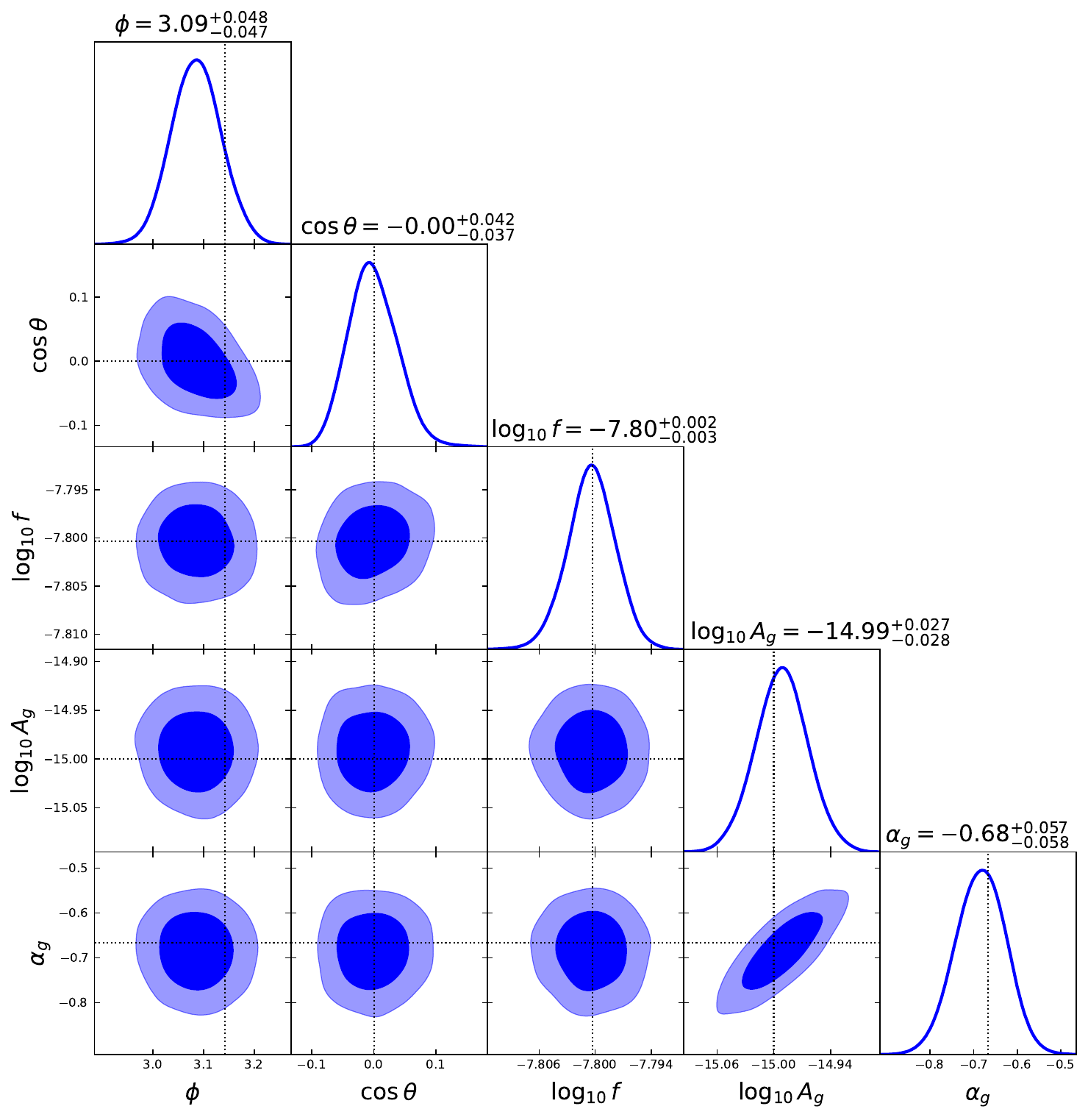}
\caption{Results of \textit{Case~1}. Recovered posterior distribution (blue) obtained by applying our proposed likelihood based on the $\Fe$-statistic to the mock dataset. The dataset assumes a PTA with $N_\mathrm{p}=20$ and includes white noise, a single CGW, and a GWB in the timing residuals. The black dotted lines indicate the injected values of the CGW parameters ($\phi$, $\theta$, $f$) and GWB parameters ($A_\mathrm{g}$,$\alpha_g$) as shown in Table~\ref{tab:inj_params}. The title of each panel shows the median and the $1\sigma$ credible interval.
}
\label{fig:case1_1}
\end{figure}
Figure~\ref{fig:case1_1} shows the posterior distributions obtained by applying the reduced likelihood to a mock dataset containing white noise, a GWB, and a single CGW (Earth term only), for a PTA with $N_\mathrm{p} = 20$.
All injected parameters are successfully recovered within the $1\sigma$ credible intervals. Moreover, no apparent degeneracy is found between the CGW and GWB parameters.
Although the CGW and the GWB overlap at $f=f_{\rm obs}$, the GWB parameters are constrained by information from the entire frequency range rather than a single frequency bin,
which allows the two contributions to be separated.
Notably, the reduced likelihood can recover both the CGW and the GWB with only 5 free parameters, compared with 9 in a brute-force search over all parameters.

\begin{figure}
\centering
\includegraphics[width=0.8\columnwidth]{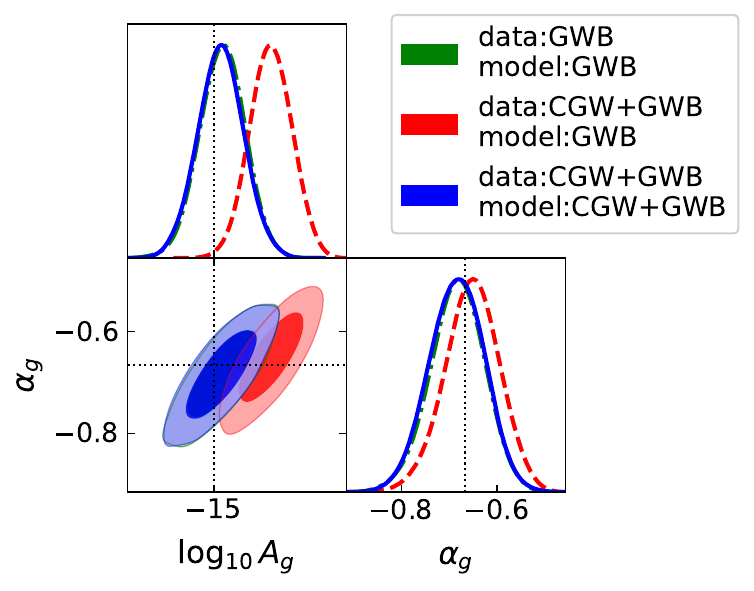}
\caption{Results of \textit{Case~1}. Comparison of GWB parameter estimation using different datasets and models. The green contours show the posterior distributions obtained from a dataset containing only white noise and a GWB. The red and blue contours are obtained from a dataset that additionally includes a single CGW. The red contours are derived using a GWB-only model, whereas the blue contours are derived using a model that includes both a CGW and a GWB through the proposed reduced likelihood. The black dotted lines indicate the injected parameter values, which are identical to those adopted in Fig.~\ref{fig:case1_1}.
}
\label{fig:case1_2}
\end{figure}

We also investigate the bias in the GWB estimation. 
Figure~\ref{fig:case1_2} compares the GWB posteriors obtained from the same dataset as in Fig.~\ref{fig:case1_1} using two models: one including both a CGW and a GWB (blue contours) and one including only a GWB (red contours).
For reference, we also show the posterior distributions obtained from a dataset containing only white noise and a GWB, analyzed with the GWB-only model (green contours). The red contours clearly show that neglecting the CGW contribution leads to an overestimation of the GWB power and consequently biases the inferred GWB parameters, consistent with previous studies \citep{Ferranti:2024jsh, Furusawa:2025res}. In contrast, the blue contours show that incorporating the $\Fe$-statistic into the likelihood substantially mitigates this bias. Moreover, the close agreement between the blue and green contours indicates that the proposed method recovers the GWB parameters with the same accuracy as in the absence of a CGW signal. These results demonstrate that the $\Fe$-statistic effectively separates the CGW and GWB contributions while introducing only a minimal number of additional parameters.

\subsection{Case 2: bias from pulsar term}
In Case 2, we additionally include the pulsar terms of the CGW in the mock dataset, which were omitted in Case 1, and apply our proposed likelihood. Since the $\Fe$-statistic is derived by neglecting the pulsar term, the proposed likelihood accounts only for the Earth term of a CGW as the signal, while treating white noise and the GWB as noise components. We therefore investigate how these unmodeled pulsar terms affect the simultaneous estimation of CGW and GWB parameters.

\begin{figure}
\centering
\includegraphics[width=0.99\columnwidth]{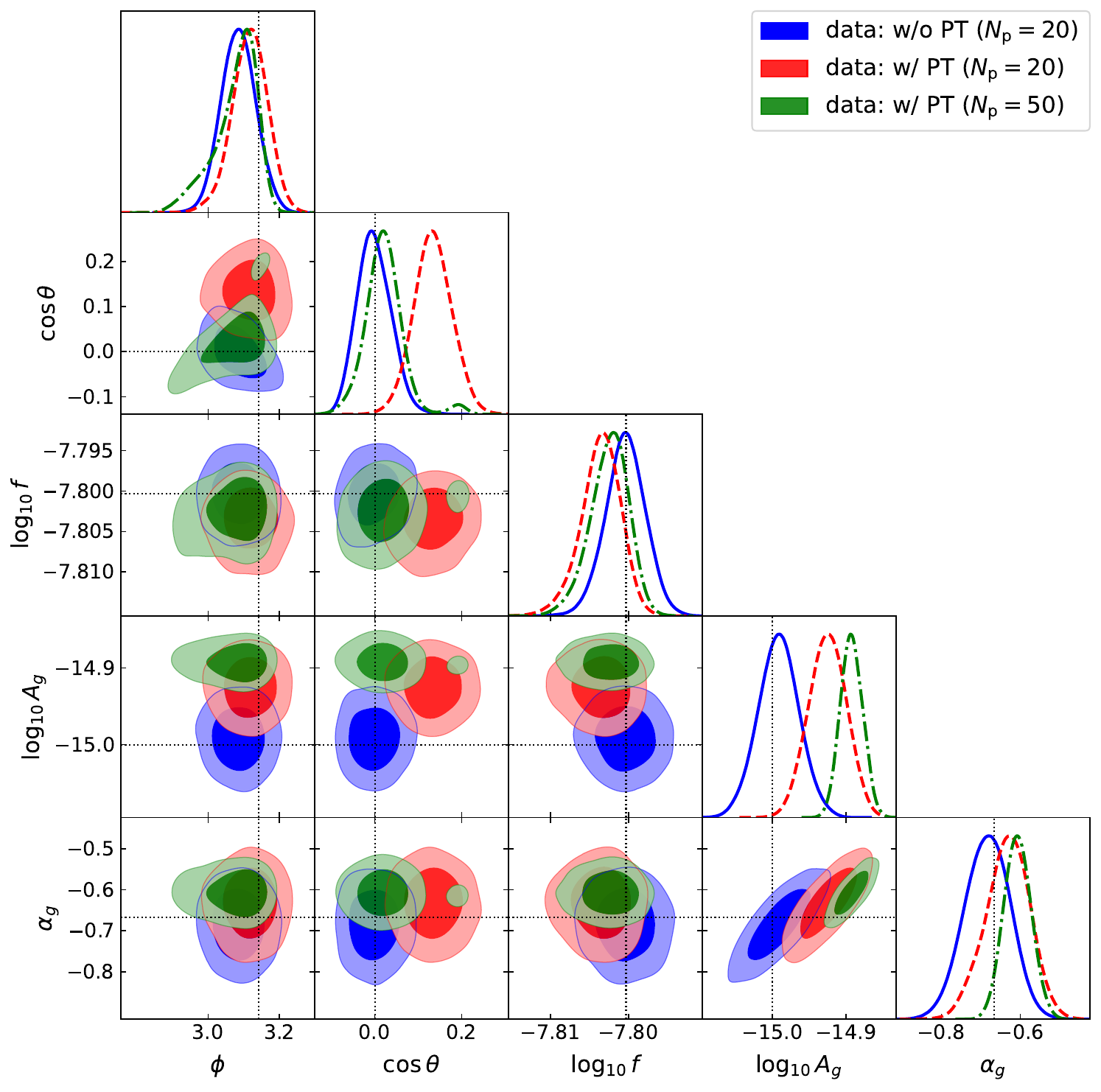}
\caption{Results of \textit{Case~2}. 
Recovered posterior distributions from three different mock datasets, demonstrating the impact of pulsar terms on parameter estimation.
The blue contours show the posterior distributions obtained from the same dataset as in Fig.~\ref{fig:case1_1} without the pulsar terms. The red and green contours are obtained from datasets with $N_\mathrm{p}=20$ and $N_\mathrm{p}=50$, respectively, both of which include the pulsar terms. The black dotted lines indicate the injected parameter values, which are identical to those adopted in Fig.~\ref{fig:case1_1}.}
\label{fig:case2_1}
\end{figure}

Figure~\ref{fig:case2_1} shows the parameter estimates obtained using our proposed likelihood for three different mock datasets:
one with $N_\mathrm{p}=20$ and no pulsar terms, corresponding to the same setup as in Case 1 (blue contours), and two others with $N_\mathrm{p}=20$ and $N_\mathrm{p}=50$ (red and green contours, respectively), both including pulsar terms. Note that since the observational GW frequency $f_\mathrm{obs}$ is sufficiently low and all pulsars are assumed to have the same distance $L_\mathrm{p}$, all pulsar terms lie within the same frequency bin as the Earth term in our simulations.

A comparison between the blue and red contours clearly shows that the pulsar terms bias the inference of both the CGW and GWB parameters, except for the CGW frequency.
Since pulsars are located at different positions, the GW reaches each pulsar at a different epoch, resulting in different GW phases for their pulsar terms. Consequently, the cross-correlations of the pulsar terms between different pulsars are negligible.
The pulsar terms therefore behave as an additional stochastic red-noise component and contribute primarily to the diagonal elements of the noise covariance matrix $\Sigma_\mathrm{n}$. As a result, the pulsar terms can be partially absorbed into the inferred noise properties, leading to an overestimation of the GWB power at $f=f_\mathrm{obs}$. This behavior is consistent with the results reported in \citet{Ferranti:2024jsh}, which used 25 mock pulsars identical to the EPTA DR2 full.
Moreover, the pulsar terms also lead to misidentification of the Earth term in a CGW, inducing a bias in the CGW parameters as shown in \citet{Zhu:2016det}.

We also test whether increasing the number of pulsars can reduce this bias, as indicated by the comparison between the red ($N_\mathrm{p}=20$) and green contours ($N_\mathrm{p}=50$).
The result suggests that increasing the number of pulsars can reduce the parameter shift in CGW estimation, which is consistent with the finding reported for the original $\Fe$-statistic in \cite{Ellis:2012zv}.
In contrast, for the GWB parameters, although the credible regions become narrower, the inferred values move farther from the injected parameters. This behavior suggests that the pulsar terms of a CGW introduce a non-vanishing bias into the estimation of the GWB.
Since the Earth term is coherent across all pulsars whereas the pulsar terms are incoherent, combining timing residuals from a larger number of pulsars enhances the former relative to the latter. Accordingly, with a sufficient number of pulsars, the pulsar terms are negligible in the CGW signal fitting, and our signal model can successfully extract the Earth term from the dataset. 
However, in the joint search considered here, the noise components are also fitted simultaneously.
As a result, the remaining contribution from the pulsar terms can leak into the noise model, leading to biased estimates of the GWB parameters even with a large number of pulsars.

Therefore, the results of Case 2 highlight the non-negligible impact of pulsar terms in future PTA analyses; even though the $\Fe$-statistic and other Earth-term-only search methods are 
computationally efficient and therefore widely used, a robust treatment of the pulsar terms will be required for the simultaneous search for CGWs and the GWB.

\subsection{Case 3: one possible prescription in noise modeling}
As a first step toward modeling the pulsar terms, we introduce an additional common uncorrelated red-noise (CURN) component in the noise model, namely $\Sigma_\mathrm{n} = \Sigma_\mathrm{WN} + \Sigma_\mathrm{GWB} + \Sigma_\mathrm{CURN}$. Since the pulsar terms have the same GW frequency $f=f_\mathrm{obs}$ and nearly the same amplitude $h_{s,\mathrm{PT}}$ for all pulsars in our setup, they can collectively mimic a common red-noise process. Although their phases, given by Eq.~\eqref{phase of PT}, are random and differ from pulsar to pulsar, averaging over a large number of pulsars yields an effective characteristic strain $h_{c,\mathrm{PT}}=h_{s,\mathrm{PT}}\sqrt{fT_{\rm obs}}$, suggesting that part of the pulsar-term contribution can be captured by a CURN component.
Because incorporating a CURN in the noise model adds just one parameter to the standard approach, namely $h_{c,\mathrm{PT}}$ at the CGW frequency, this approach serves as a minimal prescription to reduce the bias from pulsar terms.

In the following, we examine whether CURN can absorb the impact of the pulsar terms.
For simplicity, we fix the observed GW frequency and model the CURN at $f=f_\mathrm{obs}$. Thus, in our model, the CURN is characterized by a single parameter: the characteristic strain $h_\mathrm{c,PT}(f_\mathrm{obs})$. In a more general case, the GW frequency would not be fixed and the CURN would be described by a free spectrum. However, since estimating the GW frequency is essentially unaffected by the pulsar terms, as shown in Fig.~\ref{fig:case2_1}, we expect this simplified treatment to yield results similar to those from a fully generalized analysis.

\begin{figure}
\centering
\includegraphics[width=0.99\columnwidth]{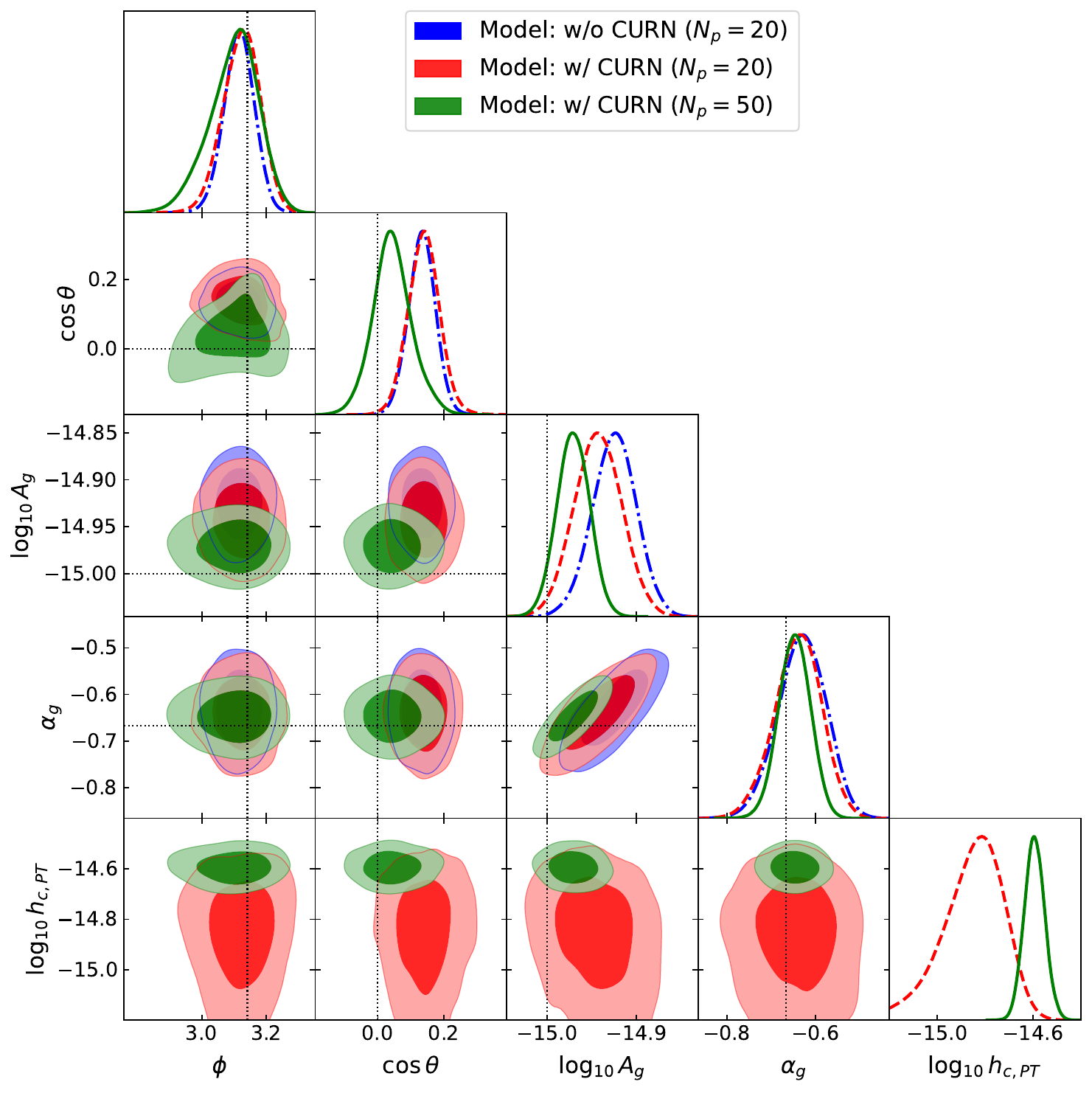}
\caption{Results of \textit{Case~3}. 
Posterior distributions recovered with and without CURN in the noise model, demonstrating how the inclusion of CURN mitigates the bias induced by the pulsar terms.
The blue contours show the posterior distributions obtained from the same dataset as the red contours in Fig.~\ref{fig:case2_1}, with standard noise modeling. The red and green contours correspond to datasets with $N_\mathrm{p}=20$ and $N_\mathrm{p}=50$, respectively, for which CURN is included in the noise model. The injected parameter values, shown by the black dotted lines, are identical to those adopted in Fig.~\ref{fig:case1_1}. 
No injected value is shown for the characteristic strain of the CURN, $h_\mathrm{c,PT}$, since the CURN is not injected as a separate component but arises from the pulsar terms, and its effective value cannot be estimated accurately.
}
\label{fig:case3_1}
\end{figure}

Figure~\ref{fig:case3_1} shows the performance of our improved noise modeling.
We consider three analyses: one with $N_\mathrm{p}=20$, analyzed without CURN modeling (blue contours), corresponding to the same setup as the red contours in Fig.~\ref{fig:case2_1}, and two others with $N_\mathrm{p}=20$ and $N_\mathrm{p}=50$, including CURN  in the noise model (red and green contours, respectively).

A comparison between the blue and red contours indicates that CURN partially mitigates the bias introduced by the pulsar terms. Specifically, the overestimation of the GWB power is reduced, whereas the credible region for the CGW sky localization is slightly broadened. 
The green contours further show that increasing the number of pulsars improves the sky localization, with the injected position lying within approximately the $1\sigma$~credible region. Moreover, the larger number of pulsars enhances the ability of CURN to absorb the pulsar-term contribution and suppress the bias in the GWB power, enabling the injected GWB parameters to be recovered within the $2\sigma$ credible region.

As a caveat, although the CURN model can alleviate the bias from the pulsar terms in our simulation, it does not account for the spatial pattern of the pulsar-term auto-correlations.
Unlike the common processes typically modeled in PTA analyses, the pulsar terms follow a distinct spatial pattern~\citep{Schult:2025exp,Mingarelli:2026fin}
\begin{equation}
    \Gamma_{\alpha \beta}^\mathrm{PT}(\hat{\Omega}) =\delta_{\alpha\beta}\sum_{A=+,\times} [F_\alpha^{A}(\hat{\Omega})]^2.
    \label{eq:spikepixel}
\end{equation}
Consequently, CURN cannot fully reproduce this spatial structure, and a fraction of pulsar-term power is still absorbed into the inferred GWB component. Strictly speaking, the pulsar-term auto-correlation depends on the extrinsic parameters $(\iota, \psi)$, and Eq.~\eqref{eq:spikepixel} corresponds to its polarization-averaged form. Since these parameters are analytically maximized out in the $\Fe$-statistic, this spatial structure cannot be fully incorporated into the reduced likelihood. Therefore, developing an effective way to model this contribution within the likelihood framework remains an important subject for future work.

In summary, CURN can improve the simultaneous estimation of CGW and GWB parameters; however, it does not provide a complete solution for the simultaneous search based on the $\Fe$-statistic.
Moreover, when the observed GW frequency is high, the pulsar terms appear at frequencies different from those of the Earth term and behave as independent red-noise processes for individual pulsars~(see Fig.4 of \citet{Witt:2026nvk}). In such cases, our CURN model, which assumes that the pulsar terms are concentrated in a single frequency bin, is not expected to adequately capture their impact. Introducing an independent red-noise component with a free spectrum for each pulsar may provide a more accurate description of the pulsar-term contribution than CURN. However, such an approach would substantially increase the dimensionality of the parameter space.
Therefore, more effective noise modeling is needed to develop an efficient algorithm for the simultaneous search for CGWs and the GWB.

\section{summary and discussion}
\label{sec:summary&discussion}
With the increasing sensitivity of PTA observations and the expected high-significance detection of a GWB in the near future, it is anticipated that multiple CGWs will be resolved together with the GWB in the SKA era.
The coexistence of a GWB and multiple CGWs will require a simultaneous search for these signals, leading to high-dimensional parameter estimation and substantial computational cost. One possible approach is the $\Fe$-statistic, which efficiently resolves multiple CGWs with a reduced set of parameters. 

In this work, we extend our previous study \citep{Furusawa:2025res} and apply the $\Fe$-statistic within a Bayesian framework to simple mock datasets containing one CGW and a GWB. Our results demonstrate that the $\Fe$-statistic can successfully separate CGWs from a GWB when pulsar terms are absent. However, in the more realistic case where pulsar terms are present, they act as an additional noise component and bias the inference of both CGW and GWB parameters. 
While the bias in the CGW parameters decreases as the number of pulsars increases, the bias in the GWB parameters persists even with a large number of pulsars.
Motivated by this finding, we propose incorporating common uncorrelated red noise (CURN) into the noise model and show that this improved noise modeling can recover the CGW sky location and mitigate the overestimation of the GWB amplitude with a sufficient number of pulsars.
To further improve the performance, 
it would be necessary to account for the spatial pattern of pulsar terms in the noise covariance matrix (see e.g.,~\cite{Schult:2025exp,Mingarelli:2026fin}). 

Other related approaches, such as the $\Fp$- and $\mathcal{T}$-statistics, can also resolve CGWs with a small number of parameters while incorporating pulsar terms in their formulations~\cite{Ellis:2012zv,Sardesai:2025opt,Tao:2026red}.
These methods might therefore provide alternative routes to constructing efficient algorithms instead of the $\Fe$-statistic. However, when the noise covariance matrix $\Sigma_\mathrm{n}$ contains a GWB contribution and therefore includes off-diagonal terms, analytical maximization of the likelihood is expected to become mathematically challenging.

Alternatively, modeling both the Earth and pulsar terms as signal components can recover unbiased results, as demonstrated by \citet{Ferranti:2024jsh}. However, such analyses are computationally expensive; thus, efficient numerical techniques and Bayesian inference algorithms are required \citep{Becsy:2022pnr,Gundersen:2024rap}. In addition, accurately determining pulsar distances from electromagnetic observations will be necessary for identifying pulsar terms more precisely \citep{Kato:2023pre,Kato:2025rea,Wen:2026fro}.

In summary, this paper highlights the potential of efficiently separating a single CGW from a GWB using the $\Fe$-statistic and other Earth-term-only approaches. 
Previously, \citet{Charisi:2023eff} showed that the Earth-term-only approach is computationally efficient for estimating CGW parameters in targeted multi-messenger searches.
Also, \citet{Babak:2011mr}~and~\citet{Petiteau:2012ib} suggested that the $\Fe$-statistic can resolve multiple CGWs when applied with an appropriate optimization algorithm such as a genetic algorithm.
Moreover, \citet{Goncharov:2026cdh} shows that incorporating the joint search for a single CGW and a GWB can improve identification of the astrophysical SMBH population using a hierarchical model.
While these methods are certainly effective in CGW-only searches, pulsar terms remain a non-negligible source of bias when a GWB is jointly analyzed with CGWs. Developing effective prescriptions to account for their contribution will therefore be crucial for future PTA analyses.

\section*{acknowledgments}
KF is supported by Japan Society for the Promotion of Science (JSPS) KAKENHI Grant Number JP25KJ1388.
KI is supported in part by JSPS KAKENHI Grant Number JP24K00625 and the JST FOREST Program JPMJFR20352935.  
SK is supported by the I+D grant PID2023-149018NB-C42 and the Grant IFT Centro de Excelencia Severo Ochoa No CEX2020-001007-S, funded by MCIN/AEI/10.13039/501100011033, the Leonardo Grant for Scientific Research and Cultural Creation 2024 from the BBVA Foundation, and JSPS KAKENHI Grant no. JP23H00110 and JP24K00624.

\section*{Data Availability}
The data underlying this paper will be shared on reasonable request to the corresponding author.

\nocite{*}

\newpage

\bibliography{ref}

\end{document}